\documentclass[copyright,creativecommons]{eptcs}
\providecommand{\event}{ThEdu 2026}

\usepackage{underscore}
\usepackage[T1]{fontenc}
\usepackage{subcaption}
\usepackage{graphicx}
\usepackage{amsmath}
\usepackage{amssymb}
\usepackage{cite}
\usepackage{cleveref}
\usepackage{tikz}
\usepackage{tabularx}
\usepackage[most]{tcolorbox}

\RequirePackage{array}
\newenvironment{authors}[1]%
  {\begingroup
   \newcommand\estyle{}%
   \renewcommand\institute[1]%
     {\\\multicolumn{#1}{@{}c@{}}{\scriptsize\begin{tabular}[t]{@{}>{\footnotesize}c@{}}##1\end{tabular}}}%
   \renewcommand\email[1]%
     {\gdef\estyle{\footnotesize\ttfamily}\\##1\gdef\estyle{}}
   \begin{tabular}[t]{@{}*{#1}{>{\estyle}c}@{}}
  }%
  {\end{tabular}%
   \endgroup
  }

\title{CoreCalc: A Core Sequent Calculus Tool}

\author{
  \begin{authors}{1}
    Jørgen Villadsen
      \institute{Technical University of Denmark, Kongens Lyngby, Denmark}
      \email{jovi@dtu.dk}
  \end{authors}
}

\def\authorrunning{J. Villadsen}
\def\titlerunning{CoreCalc: A Core Sequent Calculus Tool}

\usepackage{latexsym}

\DeclareUnicodeCharacter{00A4}{\raisebox{.08ex}{$\scriptstyle\:\text{\textcurrency}\:$}}
\DeclareUnicodeCharacter{03BB}{\mbox{$\lambda$}}
\DeclareUnicodeCharacter{2192}{\mbox{$\rightarrow$}}
\DeclareUnicodeCharacter{219D}{\mbox{$\leadsto$}}
\DeclareUnicodeCharacter{21D2}{\mbox{$\Rightarrow$}}
\DeclareUnicodeCharacter{2200}{\mbox{$\forall$}}
\DeclareUnicodeCharacter{2208}{\mbox{$\in$}}
\DeclareUnicodeCharacter{2227}{\mbox{$\wedge$}}
\DeclareUnicodeCharacter{223C}{\mbox{$\sim$}}
\DeclareUnicodeCharacter{2261}{\mbox{$\equiv$}}
\DeclareUnicodeCharacter{2264}{\mbox{$\leq$}}
\DeclareUnicodeCharacter{2286}{\mbox{$\subseteq$}}
\DeclareUnicodeCharacter{22A2}{\mbox{$\vdash$}}
\DeclareUnicodeCharacter{22A5}{\mbox{$\bot$}}
\DeclareUnicodeCharacter{22A8}{\mbox{$\models$}}
\DeclareUnicodeCharacter{22A9}{\mbox{$\Vdash$}}
\DeclareUnicodeCharacter{22C0}{\mbox{$\bigwedge$}}
\DeclareUnicodeCharacter{22C5}{\mbox{$\cdot$}}
\DeclareUnicodeCharacter{22C6}{\mbox{$\star$}}
\DeclareUnicodeCharacter{2759}{\mbox{$|$}}
\DeclareUnicodeCharacter{27E6}{\mbox{$[\![ $}}
\DeclareUnicodeCharacter{27E7}{\mbox{$]\!] $}}
\DeclareUnicodeCharacter{27F6}{\mbox{$\longrightarrow$}}
\DeclareUnicodeCharacter{27F7}{\mbox{$\longleftrightarrow$}}
\DeclareUnicodeCharacter{27F9}{\mbox{$\Longrightarrow$}}
\DeclareUnicodeCharacter{2AA2}{\raisebox{.25ex}{$\scriptstyle>\!>$}}
\DeclareUnicodeCharacter{2228}{\mbox{$\vee$}}
\DeclareUnicodeCharacter{2203}{\mbox{$\exists$}}
\DeclareUnicodeCharacter{2229}{\mbox{$\cap$}}
\DeclareUnicodeCharacter{2260}{\mbox{$\neq$}}
\DeclareUnicodeCharacter{2211}{\mbox{$\sum$}}
\DeclareUnicodeCharacter{2287}{\mbox{$\supseteq$}}

\let\isa=\texttt

\def\cons{\texttt{\#}}

\begin{document}
\maketitle

\begin{abstract}
We present a tool for teaching classical propositional logic using the sequent calculus.
The tool is a concise formalization in the Isabelle proof assistant.
The formalization shows that the proof system is sound and complete.
The tool has been used for several years as a gentle introduction to propositional logic and automated reasoning in courses for computer science students.
\end{abstract}

\section{Introduction}

We present CoreCalc, a tool designed to facilitate the teaching of classical propositional logic through the sequent calculus. While the sequent calculus provides a systematic and transparent method for logical deduction, students often struggle with the manual book-keeping and the rigorous application of rules required in formal proofs.

CoreCalc addresses these challenges by providing a concise formalization within the Isabelle proof assistant. By leveraging Isabelle’s proof-checking engine, the tool offers students immediate, interactive feedback, ensuring that every step of their derivation is logically sound.
Proof examples can be found in the next section and in \cref{sec:examples}.

The formalization is intentionally minimal to remain accessible to students with only a basic understanding of functional programming and formal logic. Despite its simplicity, we demonstrate that the proof system is both sound and complete. 

The tool has been successfully integrated into computer science curricula for several years, serving as a gentle bridge between introductory propositional logic and more advanced automated reasoning.
As partial evidence for this statement we refer to the "Information" tab in the course database:
\begin{center}
    \url{https://kurser.dtu.dk/course/02256}
\end{center}
The tool, or earlier prototypes, has been used in the first weeks of the MSc course "02256 Automated Reasoning" in addition to the standard "Programming and Proving in Isabelle/HOL" tutorial. The course evaluations and grade distributions are available online.

The course evaluation results indicate a positive perception of learning outcomes among the participating students. Out of a total cohort of 50 students, 12 responded to the statement regarding whether they had learned a lot during the course. A significant majority of 75.00$\%$ of respondents expressed agreement, comprising 41.67$\%$ who agreed (5 students) and 33.33$\%$ who strongly agreed (4 students). In contrast, 16.67$\%$ disagreed (2 students), while a small minority of 8.33$\%$ remained neutral (1 student); no respondents selected the "strongly disagree" category. While the overall response rate is relatively low compared to the total enrollment, which is in fact common at our university, the descriptive data suggests that the curriculum successfully facilitated a substantial level of knowledge acquisition for the majority of the survey participants.

Regarding the alignment between pedagogy and course objectives, the evaluation data demonstrates that a clear majority of respondents perceive the course activities as well-suited to the intended learning goals. Out of the 12 students, 66.66$\%$ expressed agreement with the statement, split equally between 33.33$\%$ who agreed (4 students) and 33.33$\%$ who strongly agreed (4 students). A quarter of the respondents (25.00$\%$) held a neutral position, choosing "neither agree nor disagree" (3 students), while a small minority of 8.33$\%$ disagreed (1 student). No participants strongly disagreed with the statement. These findings suggest that the instructional design and learning activities were generally successful in supporting the formal curriculum framework and guiding students toward the established learning objectives.

The final academic performance data reflects a strong overall achievement across the cohort, with a total of 34 passing students. Grade A was the most frequent outcome, achieved by 18 students. This was followed by Grade B, which was awarded to 8 students, and Grade C, earned by 5 students. The lower passing tiers were less populated, with 2 students receiving Grade D and a single student receiving Grade E. This distribution shows that the vast majority of the passing students achieved high marks, with over half of this group securing the highest possible grade. In total, 54 students registered for the exam, which is slightly higher than the total cohort of 50 students following the course, because students can register directly for the exam as well. From those 50 students, 13 students failed the course and the rest did not appear for the written exam. The large number of students failing or not showing up may be due to university rules about retaking exams. Since students cannot retake a course once they pass it, those who want a better grade face a problem. As a result, some students choose to fail on purpose or skip the exam. By failing, they keep the right to take the course again later. This gives them more time to study the course topics and get a higher grade on their next attempt.

In parallel with CoreCalc, we cover the dense material in the standard "Programming and Proving in Isabelle/HOL" tutorial. For instance, pages 18--20 explain the formal proof of equivalence between the list reversal function with quadratic worst-case running time, due to calling the list append function for each element, and the linear-time version of reversal, which requires an extra argument to accumulate the result gradually.
In Isabelle/HOL, the equivalence is proved in two steps by the induction and automation methods.
Only later does the tutorial consider advanced proof methods. Going through the more complicated formal soundness and completeness proof in CoreCalc is beneficial at the start of the course (even if some parts are not fully clear to all students).
Also the examples and exercises in classical propositional logic, as discussed in the following sections, provide the students with a good understanding of mathematical logic, in particular the sequent calculus, which is used in Isabelle/HOL's \isa{auto} proof method.

\section{A Simple Example in CoreCalc}

The full formalization is provided in the Appendix. In the following subsections, we demonstrate the tool's flexibility by exploring three distinct variants of a proof for Clavius's Law. Although the proofs use the same right and left rules for implication and negation and the differences are small, they help student understand the proof structure and the details of the Isabelle formalization.

\subsection*{First Variant}

This variant uses \isa{Basic} as soon as possible and also at the end.
The appropriate right and left rules for implication and negation are used.
The resulting proof is automatically verified by Isabelle.

\begin{small}

\begin{verbatim}
proposition ‹[] ⪢ [(∼ p → p) → p]›
proof -
  from Imp_R have ?thesis if ‹[∼ p → p] ⪢ [p]›
    using that by force
  with Imp_L have ?thesis if ‹[] ⪢ [∼ p, p]› and ‹[p] ⪢ [p]›
    using that by force
  with Basic have ?thesis if ‹[] ⪢ [∼ p, p]›
    using that by force
  with Neg_R have ?thesis if ‹[p] ⪢ [p]›
    using that by force
  with Basic show ?thesis
    by force
qed
\end{verbatim}

\end{small}

The students use the definitions and examples provided in the following section and in the Appendix.
Only a very basic knowledge of the Isabelle proof assistant is required.
Much of the proof text is boilerplate that can be obtained from the key examples discussed later.
The students are guided by the feedback from the editor too.

\subsection*{Second Variant}

This variant uses \isa{Basic} at the end only.

\begin{small}

\begin{verbatim}
proposition ‹[] ⪢ [(∼ p → p) → p]›
proof -
  from Imp_R have ?thesis if ‹[∼ p → p] ⪢ [p]›
    using that by force
  with Imp_L have ?thesis if ‹[] ⪢ [∼ p, p]› and ‹[p] ⪢ [p]›
    using that by force
  with Neg_R have ?thesis if ‹[p] ⪢ [p]› and ‹[p] ⪢ [p]›
    using that by force
  with Basic show ?thesis
    by force
qed
\end{verbatim}

\end{small}

This approach ensures that every logical operator is fully processed before the proof is closed. While it requires a longer line for negation than the first variant, it offers a more exhaustive look at the interplay between the negation and implication rules.

\subsection*{Third Variant}

This variant is as compact as possible. 

\begin{small}

\begin{verbatim}
proposition ‹[] ⪢ [(∼ p → p) → p]›
proof -
  from Imp_R have ?thesis if ‹[∼ p → p] ⪢ [p]›
    using that by force
  with Imp_L have ?thesis if ‹[] ⪢ [∼ p, p]› and ‹[p] ⪢ [p]›
    using that by force
  with Neg_R have ?thesis if ‹[p] ⪢ [p]›
    using that by force
  with Basic show ?thesis
    by force
qed
\end{verbatim}

\end{small}

This final variant demonstrates the efficiency of the tool by minimizing redundancy on the line for negation. By combining the power of Isabelle's proof automation with a strategic application of rules, it provides a streamlined proof that remains fully readable and verifiable.

Further examples can be found in \cref{sec:examples}.

\section{The Isabelle Formalization of the Sequent Calculus}

We present a formalization of a sequent calculus and an automatic theorem prover implementing a complete proof search strategy for classical propositional logic.
The definitions and proofs are formalized in Isabelle/HOL, and are presented in Listing 1 and Listing 2.
We will go through the formalization, explaining the fine points of each definition and proof.

We begin at the top of Listing 1, with the definition of a formula, \isa{form}.
Formulas are defined as a \emph{datatype}, which means that the type of formulas contains every formula that can be finitely constructed using the \emph{constructors}: \isa{Pro}, \isa{Neg} and \isa{Imp}.

\begin{small}

\begin{verbatim}
datatype form =
  Pro nat (‹⋅›) |
  Neg form (‹∼›) |
  Imp form form (infixr ‹→› 100)
\end{verbatim}

\end{small}

The constructor \isa{Pro} represents atomic propositions, which can take on a value of either true or false.
Atomic propositions represent concrete statements such as ``it is raining'' or ``the Earth is flat'', which are either true or false.
Working with abstract atomic propositions lets us state things more generally than if we worked with concrete statements.
The names of atomic propositions are represented using the type of natural numbers, \isa{nat}, and we define the syntax \( \cdot \) to mark a natural number as being the name of an atomic proposition, such that we can write e.g.\ \( \cdot 2 \) for the atomic proposition named \( 2 \).
We could also have used any other type (e.g.\ strings) for names, but natural numbers are efficient and easy to type in examples.
The constructor \isa{Neg} represents negation of a formula.
The constructor \isa{Imp} represents implication from one formula to another.
We define the infix syntax \( \rightarrow \) such that we can write e.g.\ \(p \rightarrow q \) for the implication from some formula \( p \) to some formula \( q \) (as usual, the arrow associates to the right).

We now have a syntax for writing formulas, but we have not yet defined what the formulas actually mean.
We noted above that atomic propositions can take on a value of either true or false, and we will now formalize this notion.
We thus introduce the notion of an \emph{interpretation}, \( I \), which is a (total) function assigning truth values to each atomic proposition name (natural number).
For instance, the interpretation could assign the value true to an atomic proposition representing the statement ``it is raining'' if it is currently raining.
An interpretation gives meaning to the individual atomic propositions, but we still need to formally define the meaning of formulas.
The function \isa{semantics} defines what a formula means under a specific interpretation by performing a recursive case analysis on the constructors a formula can be made up of.

\begin{small}

\begin{verbatim}
primrec semantics (infix ‹⊨› 50) where
  ‹I ⊨ ⋅n = I n› |
  ‹I ⊨ ∼ p = (¬ I ⊨ p)› |
  ‹I ⊨ p → q = (I ⊨ p ⟶ I ⊨ q)›
\end{verbatim}

\end{small}

The function is primitive recursive (therefore it is possible to predetermine an upper bound on the number of iterations it will need), and we immediately define the infix syntax \( \vDash \) such that we can write e.g.\ \( I \vDash p \) for the semantics of the formula \( p \) under the interpretation \( I \).
If the formula is an atomic proposition, the semantics of the formula is just the truth value that the interpretation assigns to that atomic proposition, which can be retrieved by applying the function \( I \) to the atomic proposition name \( n \).
If the formula is an implication from one formula to another, we delegate the semantics to the metalogic by first recursively determining the truth value of each subformula, then using the implication arrow from Isabelle/HOL (note the slightly longer arrow on the right in the definition of the semantics function) to determine the truth value of the implication.

We now have a way to determine the meaning of any formula in our logic under a specific interpretation: use the semantics function to calculate the truth value.
We are, however, often interested in more general questions about formulas, and in particular we would like to know whether some formulas evaluate to true no matter which interpretation they are evaluated under.
We call such formulas \emph{valid} and define a \emph{sequent calculus} as a proof system with which to show that formulas are valid.
A \emph{sequent} consists of two lists of formulas: the antecedent and the consequent.
The intended meaning of a sequent is that if all of the formulas in the antecedent evaluate to true (under some interpretation), then one of the formulas in the consequent also evaluates to true.
This idea is formalized in the sequent semantics \isa{sc}, which evaluates to true if all of the formulas in the antecedent \( X \) (viewed as a set) evaluating to true (under the interpretation \( I \)) implies that at least one of the formulas in the consequent \( Y \) (viewed as a set) evaluates to true.

Like formulas, sequents are valid if their semantics evaluate to true under all interpretations.
We can reason about the validity of sequents using a number of rules, which together with an axiom form the sequent calculus \isa{SC}.

\begin{small}

\begin{verbatim}
inductive SC (infix ‹⪢› 50) where
  Neg_L: ‹∼ p # X ⪢ Y› if ‹X ⪢ p # Y› |
  Neg_R: ‹X ⪢ ∼ p # Y› if ‹p # X ⪢ Y› |
  Imp_L: ‹p → q # X ⪢ Y› if ‹X ⪢ p # Y› and ‹q # X ⪢ Y› |
  Imp_R: ‹X ⪢ p → q # Y› if ‹p # X ⪢ q # Y› |
  Set_L: ‹X' ⪢ Y› if ‹X ⪢ Y› and ‹set X' = set X› |
  Set_R: ‹X ⪢ Y'› if ‹X ⪢ Y› and ‹set Y' = set Y› |
  Basic: ‹p # _ ⪢ p # _›
\end{verbatim}

\end{small}

The sequent calculus is an inductively defined relation, which means that the relation includes the smallest (but still infinite) set of sequents that satisfy the rules and the axiom.
We immediately define the syntax \( \gg \) such that we can write e.g.\ \( X \gg Y \) for the statement that the sequent consisting of the antecedent \( X \) and the consequent \( Y \) is valid.
The basic axiom of our sequent calculus (\isa{Basic}) states that if the same formula is the head of both the antecedent and the consequent, then the sequent is valid.
This should be intuitively clear, since validity means we assume that all of the formulas in the antecedent evaluate to true, and then have to find a formula in the consequent that evaluates to true.

The rules \isa{Set\_L} and \isa{Set\_R} extend the system with so-called \emph{structural rules} by allowing us to reorder, duplicate, and deduplicate the elements in the antecedent and the consequent of a sequent, respectively.
We formalize this by stating that the validity of a sequent can be established by providing another valid sequent which has the same antecedent (respectively consequent) when they are viewed as sets.

This completes the definition of our sequent calculus.
Note that we have so far only informally argued why the calculus seems appropriate as a proof system for validity.
We will return to the formal proof later.

\section{The Automatic Prover (Micro-Prover)}

The sequent calculus can be used to prove the validity of formulas as we will see in \cref{sec:examples}, but the proofs quickly become large and unwieldy.
Since propositional logic is decidable, it is possible to design a program which can decide whether any formula is valid or not.
In this section, we will go through a simple implementation of such a program, namely the function \isa{mp}.
This function essentially implements an ordering on the rules of the sequent calculus \isa{SC} by iterating through the antecedent and consequent and reducing them to lists of names of atomic propositions.

\begin{small}

\begin{verbatim}
function mp where
  ‹mp A B (∼ p # C) [] = mp A B C [p]› |
  ‹mp A B C (∼ p # D) = mp A B (p # C) D› |
  ‹mp A B (p → q # C) [] = (mp A B C [p] ∧ mp A B (q # C) [])› |
  ‹mp A B C (p → q # D) = mp A B (p # C) (q # D)› |
  ‹mp A B [] [] = (set A ∩ set B ≠ {})› |
  ‹mp A B (⋅n # C) [] = mp (n # A) B C []› |
  ‹mp A B C (⋅n # D) = mp A (n # B) C D›
  by pat_completeness simp_all
\end{verbatim}

\end{small}

The function is defined recursively by pattern matching and takes four arguments:
\begin{description}
\item[A:] a list of atomic proposition names found in the antecedent
\item[B:] a list of atomic proposition names found in the consequent
\item[C:] an antecedent
\item[D:] a consequent
\end{description}
The intention is that only \isa{C} and \isa{D} are non-empty when calling the function, and that \isa{A} and \isa{B} are only used in the recursive steps.

The first case of the function is matched when both \isa{C} and \isa{D} are empty, and simulates the rule \isa{Basic} from the sequent calculus by checking whether the lists of atomic proposition names \isa{A} and \isa{B} have any elements in common, returning true if they do and false otherwise.
This is the only case that terminates the function, just as \isa{Basic} is the only axiom in the proof system.

The next case is matched when an implication is at the head of the antecedent and the consequent is empty.
This case simulates the rule \isa{Imp\_L} and similarly recurses into two cases where the two sides of the implication are added to the consequent and the antecedent, respectively.
Requiring that the consequent is empty before matching on the antecedent imposes an order on the function cases, simplifying the termination argument later.
The third case is matched when an implication is at the head of the consequent, and simulates the rule \isa{Imp\_R} quite directly.

The fourth is matched when an atomic proposition is at the head of the antecedent.
The name of the atomic proposition is added to the list of names of atomic propositions \isa{A}.
The fifth case is similar, but for the consequent, and instead adds the name to \isa{B}.

The function \isa{mp} does not obviously terminate.
This means that we can not rely on Isabelle/HOL's usual automation for defining the function like we did with the primitive recursive \isa{semantics} function.
Instead, we use the \isa{function} keyword when defining the function to manually take of the necessary arguments.
The first thing we need to prove is that the patterns we have provided in the cases are actually enough to match every possible argument.
It is easy to see that our patterns do in fact match every possible argument, and the proof can be completed by the automatic \isa{pat\_completeness} tactic.

Next, we need to prove that the function eventually terminates for every possible argument, and this time the argument is less trivial.
We will prove termination by defining a \emph{measure} (a function mapping the arguments of \isa{mp} to a natural number) and proving that this measure decreases whenever the function recurses.
Since the measure decreases with every recursion, it will eventually reach zero, at which point the function must terminate, since the measure can no longer decrease any further.
The patterns defining \isa{mp} only match on the contents of \isa{C} and \isa{D}, so the measure does not need to depend on \isa{A} and \isa{B}.
We define the measure as two times the number of implications in \isa{C} and \isa{D} plus the length of the concatenation of \isa{C} and \isa{D}.
In the first case of \isa{mp} this measure is zero, since both lists are empty.
The second and third cases both decrease the number of implications by one in each recursive call.
The third case, however, also increases the length of the concatenation of \isa{C} and \isa{D} by one in its recursive call, which is why we multiply the number of implications by two in the measure such that it will decrease overall.
The fourth and fifth cases both decrease the length of the concatenation of \isa{C} and \isa{D} by one in their recursive calls.
The calculation can be done automatically in every case by the simplification tactic \isa{simp\_all} once the measure has been defined.
The definition of the measure itself relies on the fact that Isabelle/HOL automatically defines a \isa{size} function for every datatype which counts the number of recursive constructors applied.
For lists, this means that the size function returns the number of elements added to the list, which corresponds to the length of the list.
For formulas, this means that the size function returns the number of implications in the formula.

We have now proven that the function \isa{mp} terminates for every possible argument, but it remains to prove that the function actually returns true if and only if the sequent it is given is valid.
The lemma \isa{main} states a slightly more general result, namely that the prover returns true if and only if the sequent with the concatenation of \isa{A} (with the atomic proposition names turned into atomic propositions by applying~\( \cdot \)) and \isa{C} as antecedent and the concatenation of \isa{B} and \isa{D} as consequent is valid.

\begin{small}

\begin{verbatim}
lemma main: ‹(∀I. ⟦I⟧ (map ⋅ A @ C) (map ⋅ B @ D)) ⟷ mp A B C D›
  by (induct rule: mp.induct) (auto 5 2)
\end{verbatim}

\end{small}

The proof is by induction on the cases of \isa{mp}, and each case can be proven by the automatic tactic \isa{auto}, which in this case needs two arguments to increase the bound on the number of irreversible (``unsafe'') steps to try while proving the cases.
The proof of each case is similar to the reasoning in the previous description of how the cases of \isa{mp} simulate the rules.

Having a prover for sequents, we can easily define a prover for individual formulas by simply letting the antecedent be empty and the consequent contain only the formula.
We call this the \isa{prover}, and define the syntax \( \vdash \) such that we can write e.g.\ \( \vdash p \) for the result of applying the prover to the formula \( p \).

\begin{small}

\begin{verbatim}
definition prover (‹⊢›) where ‹⊢ p ≡ mp [] [] [] [p]›

theorem prover_correct: ‹(∀I. I ⊨ p) ⟷ ⊢ p›
  unfolding prover_def by (simp flip: main)
\end{verbatim}

\end{small}

The theorem \isa{prover\_correct} specializes the lemma \isa{main} to say that the prover returns true for a formula if and only if that formula is valid.
The theorem follows immediately from reading lemma \isa{main} from right to left and the definition of the prover.

Now that we have a prover which we know to be correct, we might want to use it.
We can of course run the prover directly in Isabelle/HOL using the rewriting system, but we will get results much faster by exporting the prover to a regular programming language, then compiling it and running it like any other program.
This will also allow us to run the prover without Isabelle.
To do this, we ask Isabelle to export code for the prover into Standard ML (SML), which will automatically generate code for all necessary definitions.
The proofs will of course not be translated, since Standard ML is just a programming language, not a proof assistant.
If we trust the translation process, however, we can conclude that the correctness theorem will also hold from the exported program, since it is generated from the Isabelle definitions.

\section{Relating the Calculus and the Prover}

So far we have defined a sequent calculus and a prover, and shown that the prover works correctly.
We have yet, however, to show that the sequent calculus is appropriate as a proof system for validity.
Since we already know that the prover works correctly, we can show this by relating the prover and the sequent calculus.

We first prove lemma \isa{MP} in Listing 2: if \isa{mp} returns true, then there is a derivation in the sequent calculus for a sequent which contains at least the arguments given to \isa{mp}.
The proof is by induction on the cases of \isa{mp}, keeping the larger sequent for the sequent calculus general.
We need to state the lemma using a potentially larger sequent for the sequent calculus derivation to obtain a strong enough induction hypothesis for the proof.

For the first case, where both \isa{C} and \isa{D} are empty, we first note that \isa{A} and \isa{B} have an element in common since \isa{mp} returned true.
This means that the larger antecedent \isa{X} and the larger consequent \isa{Y} both contain that element, so adding it again does nothing when viewing them as sets.
Knowing this, we use \isa{Set\_L} and \isa{Set\_R} to move the common element to the front of \isa{X} and \isa{Y} respectively, then conclude using the \isa{Basic} rule.

For the second case, where the head of the antecedent is an implication and \isa{D} is empty, we first note that the antecedent is included in \isa{X} and that the consequent is included in the larger consequent \( p \cons Y \).
Conversely, we next note that the antecedent is also included in the larger antecedent \( q \cons X \) and that the consequent is included in \isa{Y}.
From these two observations, we can instantiate the two induction hypotheses such that they fit rule \isa{Imp\_L} to obtain a derivation of \( (p \rightarrow q) \cons X \gg Y \).
Finally, since \( p \rightarrow q \) is already in \isa{X}, we can use \isa{Set\_L} to deduplicate \isa{X} and obtain a derivation of \( X \gg Y \).

For the third case, where the head of the consequent is an implication, we first note that the antecedent is included in the larger antecedent \( p \cons X \) and that the consequent is included in the larger consequent \( q \cons Y \).
From this observation, we can instantiate the induction hypothesis such that it fits rule \isa{Imp\_R} to obtain a derivation of \( X \gg (p \rightarrow q) \cons Y \).
Finally, since \( p \rightarrow q \) is already in \isa{Y}, we can use \isa{Set\_R} to deduplicate \isa{Y} and obtain a derivation of \( X \gg Y \).

The cases for atomic propositions are trivial since they just move the atomic propositions from one part of the larger sequent to another.
This concludes the proof of lemma \isa{MP}.

We now prove our main theorem \isa{OK}, which states that a derivation of \( X \gg Y \) can be constructed if and only if \isa{X} and \isa{Y} form a valid sequent.

\begin{small}

\begin{verbatim}
theorem OK: ‹(∀I. ⟦I⟧ X Y) ⟷ X ⪢ Y›
  by (rule, use MP main[of ‹[]› _ ‹[]› _] in simp, induct rule: SC.induct) auto
\end{verbatim}

\end{small}

We prove each direction individually.
If we know that \isa{X} and \isa{Y} form a valid sequent, we can use the fact that \isa{mp} returns true for valid sequents (lemma \isa{main}) and lemma \isa{MP} to obtain a derivation of \( X \gg Y \).
For the other direction, where we have a derivation of \( X \gg Y \), we proceed by induction on the structure of this derivation.
Each case follows immediately from the induction hypothesis.

To round off, we specialize theorem \isa{OK} to single formulas by simply instantiating the theorem with an empty antecedent and a single-formula consequent and applying the definitions of validity for sequents and formulas.

\begin{small}

\begin{verbatim}
corollary ‹(∀I. I ⊨ p) ⟷ [] ⪢ [p]›
  using OK[of ‹[]› ‹[p]›] by simp
\end{verbatim}

\end{small}

\section{Key Examples for Students}\label{sec:examples}

We now know that our sequent calculus is an appropriate proof system for validity of formulas, so we can try to prove some examples ourselves instead of using the prover:

\begin{quote}
$p \rightarrow p$
\qquad
$p \rightarrow (p \rightarrow q) \rightarrow q$
\qquad
$p \rightarrow q \rightarrow q \rightarrow p$
\end{quote}

We consider these three proofs as key examples using more or less all available proof rules, but note that only implication is used.

Our first example is the formula \( p \rightarrow p \).

\begin{small}

\begin{verbatim}
proposition ‹[] ⪢ [p → p]›
proof -
  from Imp_R have ?thesis if ‹[p] ⪢ [p]›
    using that by force
  with Basic show ?thesis
    by force
qed
\end{verbatim}

\end{small}

To prove the validity of the formula, we place it alone in the consequent of a sequent with an empty antecedent.
Since we have an implication in the consequent, we apply rule \isa{Imp\_R} to split the implication, moving the left side of the implication into the antecedent.
This means that formula \( p \) is now the head of both parts of the sequent, so we can apply rule \isa{Basic} to finish the proof that \( p \rightarrow p \) is a valid formula.

Our second example is the formula \( p \rightarrow (p \rightarrow q) \rightarrow p \).

\begin{small}

\begin{verbatim}
proposition ‹[] ⪢ [p → (p → q) → q]›
proof -
  from Imp_R have ?thesis if ‹[p] ⪢ [(p → q) → q]›
    using that by force
  with Imp_R have ?thesis if ‹[p → q, p] ⪢ [q]›
    using that by force
  with Imp_L have ?thesis if ‹[p] ⪢ [p, q]› and ‹[q, p] ⪢ [q]›
    using that by force
  with Basic show ?thesis
    by force
qed
\end{verbatim}

\end{small}

We first apply rule \isa{Imp\_R} twice to split the two outermost implications, thus moving \( p \) and \( p \rightarrow q \) into the antecedent and leaving \( q \) in the consequent.
Since we now have an implication in the head of the antecedent, we apply rule \isa{Imp\_L} to split it, thus splitting the proof in two branches.
Both branches now have the same formula at the head of both their antecedent and their consequent, and we can apply rule \isa{Basic} in both branches to finish the proof.

Our final example is the formula \( p \rightarrow q \rightarrow q \rightarrow p \).

\begin{small}

\begin{verbatim}
proposition ‹[] ⪢ [p → q → q → p]›
proof -
  from Imp_R have ?thesis if ‹[p] ⪢ [q → q → p]›
    using that by force
  with Imp_R have ?thesis if ‹[q, p] ⪢ [q → p]›
    using that by force
  with Imp_R have ?thesis if ‹[q, q, p] ⪢ [p]›
    using that by force
  with Set_L have ?thesis if ‹[p, q] ⪢ [p]›
    using that by force
  with Basic show ?thesis
    by force
qed
\end{verbatim}

\end{small}

We first apply rule \isa{Imp\_R} thrice to split the three outermost implications, thus moving \( p \) and two \( q \)'s into the antecedent and leaving \( p \) alone in the consequent.
We now have \( p \) in both the antecedent and the consequent, but in the antecedent it is not at the head of the list.
We thus use rule \isa{Set\_L} to move \( p \) to the head of the antecedent (and remove the duplicate \( q \)), then use \isa{Basic} to finish the proof.

\section{A Sample Assignment}

To reinforce the theoretical concepts and provide students with hands-on experience within the Isabelle environment, we introduce a sample assignment that mirrors our classroom practice. These exercises are designed to guide learners through increasingly complex derivations, ranging from simple identity laws to more sophisticated logical principles. By manually constructing these proofs, students develop a practical intuition for the left and right rules of the sequent calculus before transitioning to the tool's automated capabilities.

\begin{tcolorbox}[colback=white, colframe=black, arc=0mm, boxrule=0.5pt]
Consider the proofs of the three key examples:
\begin{quote}
$p \rightarrow p$

$p \rightarrow (p \rightarrow q) \rightarrow q$

$p \rightarrow q \rightarrow q \rightarrow p$
\end{quote}
Construct proofs of the following formulas:
\begin{quote}
$(p \rightarrow q) \rightarrow p \rightarrow q$

$p \rightarrow p \rightarrow q \rightarrow q$

$(p \rightarrow p \rightarrow q) \rightarrow p \rightarrow q$

$p \rightarrow q \rightarrow p$

$(p \rightarrow r) \rightarrow (r \rightarrow q) \rightarrow p \rightarrow q$

$((p \rightarrow q) \rightarrow p) \rightarrow p$
\end{quote}

Use the same style as the proofs of the three key examples.
\end{tcolorbox}

The final exercise, Peirce’s Law, is particularly noteworthy as it characterizes classical logic in terms of implication only. Students are encouraged to experiment with the different proof variants discussed earlier to find the most intuitive derivation.

\section{Related Work}

Several pedagogical tools aim to simplify the teaching of the sequent calculus. The Sequent Calculus Trainer \cite{SCT17} and the Sequent Calculus Calculator \cite{kamm2019} provide automated and manual support for proof discovery. For a more experimental approach, Sequoia \cite{ReisNH20} offers a playground for various calculi, while the Incredible Proof Machine \cite{Breitner16} uses a visual, diagrammatic interface to teach logical flow.
Other web-based frameworks like Carnap \cite{Carnap17} offer open-source environments for formal reasoning in the browser. For mobile learning, Axolotl \cite{Axolotl19} and related applications \cite{CernaSSWB20} provide self-guided study platforms for first-year computer science majors.
Like our CoreCalc tool, the foundations for all these systems remain rooted in the seminal work of Gerhard Gentzen \cite{Szabo69}.
Unlike our CoreCalc tool, none of these systems provide formal soundness and completeness proofs, nor are they implemented as a formalization in a proof assistant like Isabelle/HOL.
However, the formal logical theory behind the Incredible Proof Machine (a Haskell program compiled to JavaScript) has been formalized in Isabelle/HOL.

In the Isabelle/HOL ecosystem, work has focused on creating verified environments that balance simplicity with rigor \cite{michaelis_et_al:LIPIcs.TYPES.2017.5}. While CoreCalc focuses on propositional logic, its framework is designed for extensibility. This has already been realized through MiniCalc \cite{Villadsen25}, an extension that incorporates first-order logic and more advanced proof systems, providing replacements for the NaDeA and SeCaV proof assistants.
By moving from CoreCalc to MiniCalc, students can seamlessly transition from basic sequent calculus to handling quantifiers and predicates. This extension leverages research on verified provers and analytic completeness \cite{DBLP:journals/logcom/FromSV23}. These developments, alongside formalizations of first-order logic with functions \cite{DBLP:conf/itp/FromJ22,10.1007/978-3-031-43513-3-25}, provide a robust path for students to progress from basic propositional logic to full-scale formal verification.

The practical application of these Isabelle/HOL tools in educational settings has been extensively documented. In particular, the use of Isabelle to bridge the gap between functional programming and formal verification is explored by Lund and Villadsen \cite{10.1007/978-3-031-21743-2_31,doi:10.1142/S2196888824500064}, who demonstrate how a similar verified theorem prover for propositional logic can solve reasoning tasks and puzzles with minimal manual effort. Furthermore, Villadsen and Jacobsen \cite{FMTea} provide a detailed account of integrating Isabelle/HOL into two distinct courses on logic and automated reasoning. This work highlights how such tools can be successfully used to teach complex formal methods, reinforcing the pedagogical value of the interactive and verified environment provided by the Isabelle/HOL framework.

\section{Conclusion}

We have presented CoreCalc, a tool for teaching classical propositional logic within Isabelle/HOL, and by formalizing the sequent calculus proof system, we provide students with a rigorous yet accessible environment.
The tool bridges the gap between manual derivations and automated theorem proving.
Through a number of distinct proof variants, we illustrated how students can customize their approach, and interactive feedback from the Isabelle editor ensures logical correctness throughout the learning process.
The formalization proves both soundness and completeness, reinforcing the theoretical foundations of logic.
Years of classroom use confirm that this approach reduces the steep learning curve.
Students gain practical experience with formal methods without being overwhelmed by complexity.
In conclusion, CoreCalc remains an effective pedagogical resource for modern computer science education.

CoreCalc can be used in many ways (the notions in parentheses refer to the Appendix):

\begin{itemize}
\item Teaching just the syntax and semantics of classical propositional logic (the datatype \isa{form} and the primitive recursive function \isa{semantics}).
\item Teaching also the sequent calculus and its central property (the inductive definition \isa{SC} and the function abbreviation \isa{sc}).
\item Introducing the automatic prover (the function \isa{mp}).
\item Developing concrete sequent calculus proofs as in \cref{sec:examples}.
\end{itemize}

All of these areas are covered in our MSc course, although exercises and assignments focus on the last item.
Another possibility that we explore in class and/or exercises is to remove negation from the syntax.
Isabelle/HOL will then point out, in a highly transparent manner, the necessary changes in the semantics, the sequent calculus and the automated prover, as well as in the formal proofs.
Yet another possibility is to add a constant for falsity (with or without negation present).
Although possible, we have not so far added conjunction, disjunction and other logical operators.
After all, we consider CoreCalc as a stepping stone to MiniCalc \cite{Villadsen25}, an extension that incorporates first-order logic and natural deduction in addition to sequent calculus.

\subsection*{Acknowledgements}

Thanks to Frederik Krogsdal Jacobsen and Simon Tobias Lund for help.

\bibliographystyle{eptcs}
\bibliography{references}

\begin{thebibliography}{10}
\providecommand{\bibitemdeclare}[2]{}
\providecommand{\surnamestart}{}
\providecommand{\surnameend}{}
\providecommand{\urlprefix}{Available at }
\providecommand{\url}[1]{\texttt{#1}}
\providecommand{\href}[2]{\texttt{#2}}
\providecommand{\urlalt}[2]{\href{#1}{#2}}
\providecommand{\doi}[1]{doi:\urlalt{https://doi.org/#1}{#1}}
\providecommand{\eprint}[1]{arXiv:\urlalt{https://arxiv.org/abs/#1}{#1}}
\providecommand{\bibinfo}[2]{#2}

\bibitemdeclare{inproceedings}{Breitner16}
\bibitem{Breitner16}
\bibinfo{author}{Joachim \surnamestart Breitner\surnameend}
  (\bibinfo{year}{2016}): \emph{\bibinfo{title}{{Visual Theorem Proving with
  the Incredible Proof Machine}}}.
\newblock In \bibinfo{editor}{Jasmin~Christian \surnamestart
  Blanchette\surnameend} \& \bibinfo{editor}{Stephan \surnamestart
  Merz\surnameend}, editors: {\slshape \bibinfo{booktitle}{Interactive Theorem
  Proving - 7th International Conference, {ITP} 2016, Nancy, France, August
  22-25, 2016, Proceedings}}, {\slshape \bibinfo{series}{Lecture Notes in
  Computer Science}} \bibinfo{volume}{9807}, \bibinfo{publisher}{Springer}, pp.
  \bibinfo{pages}{123--139}, \doi{10.1007/978-3-319-43144-4_8}.

\bibitemdeclare{inproceedings}{Axolotl19}
\bibitem{Axolotl19}
\bibinfo{author}{David~M. \surnamestart Cerna\surnameend},
  \bibinfo{author}{Rafael P.~D. \surnamestart Kiesel\surnameend} \&
  \bibinfo{author}{Alexandra \surnamestart Dzhiganskaya\surnameend}
  (\bibinfo{year}{2019}): \emph{\bibinfo{title}{A Mobile Application for
  Self-Guided Study of Formal Reasoning}}.
\newblock In \bibinfo{editor}{Pedro \surnamestart Quaresma\surnameend},
  \bibinfo{editor}{Walther \surnamestart Neuper\surnameend} \&
  \bibinfo{editor}{Jo{\~{a}}o \surnamestart Marcos\surnameend}, editors:
  {\slshape \bibinfo{booktitle}{Proceedings 8th International Workshop on
  Theorem Proving Components for Educational Software, ThEdu@CADE 2019, Natal,
  Brazil, 25th August 2019}}, {\slshape \bibinfo{series}{{EPTCS}}}
  \bibinfo{volume}{313}, pp. \bibinfo{pages}{35--53},
  \doi{10.4204/EPTCS.313.3}.

\bibitemdeclare{inproceedings}{CernaSSWB20}
\bibitem{CernaSSWB20}
\bibinfo{author}{David~M. \surnamestart Cerna\surnameend},
  \bibinfo{author}{Martina \surnamestart Seidl\surnameend},
  \bibinfo{author}{Wolfgang \surnamestart Schreiner\surnameend},
  \bibinfo{author}{Wolfgang \surnamestart Windsteiger\surnameend} \&
  \bibinfo{author}{Armin \surnamestart Biere\surnameend}
  (\bibinfo{year}{2020}): \emph{\bibinfo{title}{Aiding an Introduction to
  Formal Reasoning Within a First-Year Logic Course for {CS} Majors Using a
  Mobile Self-Study App}}.
\newblock In \bibinfo{editor}{Michail~N. \surnamestart Giannakos\surnameend},
  \bibinfo{editor}{Guttorm \surnamestart Sindre\surnameend},
  \bibinfo{editor}{Andrew \surnamestart Luxton{-}Reilly\surnameend} \&
  \bibinfo{editor}{Monica \surnamestart Divitini\surnameend}, editors:
  {\slshape \bibinfo{booktitle}{Proceedings of the 2020 {ACM} Conference on
  Innovation and Technology in Computer Science Education, ITiCSE 2020,
  Trondheim, Norway, June 15-19, 2020}}, \bibinfo{publisher}{{ACM}}, pp.
  \bibinfo{pages}{61--67}, \doi{10.1145/3341525.3387409}.

\bibitemdeclare{inproceedings}{SCT17}
\bibitem{SCT17}
\bibinfo{author}{Arno \surnamestart Ehle\surnameend}, \bibinfo{author}{Norbert
  \surnamestart Hundeshagen\surnameend} \& \bibinfo{author}{Martin
  \surnamestart Lange\surnameend} (\bibinfo{year}{2017}):
  \emph{\bibinfo{title}{The Sequent Calculus Trainer with Automated Reasoning -
  Helping Students to Find Proofs}}.
\newblock In \bibinfo{editor}{Pedro \surnamestart Quaresma\surnameend} \&
  \bibinfo{editor}{Walther \surnamestart Neuper\surnameend}, editors: {\slshape
  \bibinfo{booktitle}{Proceedings 6th International Workshop on Theorem proving
  components for Educational software, ThEdu@CADE 2017, Gothenburg, Sweden, 6
  August 2017}}, {\slshape \bibinfo{series}{{EPTCS}}} \bibinfo{volume}{267},
  pp. \bibinfo{pages}{19--37}, \doi{10.4204/EPTCS.267.2}.

\bibitemdeclare{inproceedings}{DBLP:conf/itp/FromJ22}
\bibitem{DBLP:conf/itp/FromJ22}
\bibinfo{author}{Asta~Halkj{\ae}r \surnamestart From\surnameend} \&
  \bibinfo{author}{Frederik~Krogsdal \surnamestart Jacobsen\surnameend}
  (\bibinfo{year}{2022}): \emph{\bibinfo{title}{Verifying a Sequent Calculus
  Prover for First-Order Logic with Functions in {Isabelle/HOL}}}.
\newblock In: {\slshape \bibinfo{booktitle}{{ITP}}}, {\slshape
  \bibinfo{series}{LIPIcs}} \bibinfo{volume}{237}, \bibinfo{publisher}{Schloss
  Dagstuhl - Leibniz-Zentrum f{\"{u}}r Informatik}, pp.
  \bibinfo{pages}{13:1--13:22}, \doi{10.4230/LIPIcs.ITP.2022.13}.

\bibitemdeclare{article}{DBLP:journals/logcom/FromSV23}
\bibitem{DBLP:journals/logcom/FromSV23}
\bibinfo{author}{Asta~Halkj{\ae}r \surnamestart From\surnameend},
  \bibinfo{author}{Anders \surnamestart Schlichtkrull\surnameend} \&
  \bibinfo{author}{J{\o}rgen \surnamestart Villadsen\surnameend}
  (\bibinfo{year}{2023}): \emph{\bibinfo{title}{A sequent calculus for
  first-order logic formalized in {Isabelle/HOL}}}.
\newblock {\slshape \bibinfo{journal}{J. Log. Comput.}}
  \bibinfo{volume}{33}(\bibinfo{number}{4}), pp. \bibinfo{pages}{818--836},
  \doi{10.1093/logcom/exad013}.

\bibitemdeclare{inproceedings}{10.1007/978-3-031-43513-3-25}
\bibitem{10.1007/978-3-031-43513-3-25}
\bibinfo{author}{Asta~Halkj{\ae}r \surnamestart From\surnameend} \&
  \bibinfo{author}{J{\o}rgen \surnamestart Villadsen\surnameend}
  (\bibinfo{year}{2023}): \emph{\bibinfo{title}{A Naive Prover for First-Order
  Logic: A Minimal Example of Analytic Completeness}}.
\newblock In \bibinfo{editor}{Revantha \surnamestart Ramanayake\surnameend} \&
  \bibinfo{editor}{Josef \surnamestart Urban\surnameend}, editors: {\slshape
  \bibinfo{booktitle}{Automated Reasoning with Analytic Tableaux and Related
  Methods}}, \bibinfo{publisher}{Springer}, pp. \bibinfo{pages}{468--480},
  \doi{10.1007/978-3-031-43513-3_25}.

\bibitemdeclare{unpublished}{kamm2019}
\bibitem{kamm2019}
\bibinfo{author}{Matteo \surnamestart Kamm\surnameend} \& \bibinfo{author}{Mike
  \surnamestart Marti\surnameend} (\bibinfo{year}{2019}):
  \emph{\bibinfo{title}{The Sequent Calculus Calculator}}.
\newblock \bibinfo{note}{HSR Hochschule f{\"u}r Technik Rapperswil, Bachelor
  Thesis, \url{https://orix.ost.ch/handle/20.500.14978/19784}}.

\bibitemdeclare{inproceedings}{Carnap17}
\bibitem{Carnap17}
\bibinfo{author}{Graham \surnamestart Leach{-}Krouse\surnameend}
  (\bibinfo{year}{2017}): \emph{\bibinfo{title}{Carnap: An Open Framework for
  Formal Reasoning in the Browser}}.
\newblock In \bibinfo{editor}{Pedro \surnamestart Quaresma\surnameend} \&
  \bibinfo{editor}{Walther \surnamestart Neuper\surnameend}, editors: {\slshape
  \bibinfo{booktitle}{Proceedings 6th International Workshop on Theorem proving
  components for Educational software, ThEdu@CADE 2017, Gothenburg, Sweden, 6
  August 2017}}, {\slshape \bibinfo{series}{{EPTCS}}} \bibinfo{volume}{267},
  pp. \bibinfo{pages}{70--88}, \doi{10.4204/EPTCS.267.5}.

\bibitemdeclare{inproceedings}{10.1007/978-3-031-21743-2_31}
\bibitem{10.1007/978-3-031-21743-2_31}
\bibinfo{author}{Simon~Tobias \surnamestart Lund\surnameend} \&
  \bibinfo{author}{J{\o}rgen \surnamestart Villadsen\surnameend}
  (\bibinfo{year}{2022}): \emph{\bibinfo{title}{On Verified Automated Reasoning
  in Propositional Logic}}.
\newblock In \bibinfo{editor}{Ngoc~Thanh \surnamestart Nguyen\surnameend},
  \bibinfo{editor}{Tien~Khoa \surnamestart Tran\surnameend},
  \bibinfo{editor}{Ualsher \surnamestart Tukayev\surnameend},
  \bibinfo{editor}{Tzung-Pei \surnamestart Hong\surnameend},
  \bibinfo{editor}{Bogdan \surnamestart Trawi{\'{n}}ski\surnameend} \&
  \bibinfo{editor}{Edward \surnamestart Szczerbicki\surnameend}, editors:
  {\slshape \bibinfo{booktitle}{Intelligent Information and Database Systems}},
  \bibinfo{publisher}{Springer}, pp. \bibinfo{pages}{390--402},
  \doi{10.1007/978-3-031-21743-2_31}.

\bibitemdeclare{article}{doi:10.1142/S2196888824500064}
\bibitem{doi:10.1142/S2196888824500064}
\bibinfo{author}{Simon~Tobias \surnamestart Lund\surnameend} \&
  \bibinfo{author}{J\o{}rgen \surnamestart Villadsen\surnameend}
  (\bibinfo{year}{2024}): \emph{\bibinfo{title}{On Verified Automated Reasoning
  in Propositional Logic: Teaching Sequent Calculus to Computer Science
  Students}}.
\newblock {\slshape \bibinfo{journal}{Vietnam Journal of Computer Science}}
  \bibinfo{volume}{11}(\bibinfo{number}{04}), pp. \bibinfo{pages}{621--644},
  \doi{10.1142/S2196888824500064}.

\bibitemdeclare{inproceedings}{michaelis_et_al:LIPIcs.TYPES.2017.5}
\bibitem{michaelis_et_al:LIPIcs.TYPES.2017.5}
\bibinfo{author}{Julius \surnamestart Michaelis\surnameend} \&
  \bibinfo{author}{Tobias \surnamestart Nipkow\surnameend}
  (\bibinfo{year}{2019}): \emph{\bibinfo{title}{{Formalized Proof Systems for
  Propositional Logic}}}.
\newblock In: {\slshape \bibinfo{booktitle}{23rd International Conference on
  Types for Proofs and Programs (TYPES 2017)}}, {\slshape
  \bibinfo{series}{Leibniz International Proceedings in Informatics (LIPIcs)}}
  \bibinfo{volume}{104}, pp. \bibinfo{pages}{5:1--5:16},
  \doi{10.4230/LIPIcs.TYPES.2017.5}.

\bibitemdeclare{inproceedings}{ReisNH20}
\bibitem{ReisNH20}
\bibinfo{author}{Giselle \surnamestart Reis\surnameend}, \bibinfo{author}{Zan
  \surnamestart Naeem\surnameend} \& \bibinfo{author}{Mohammed \surnamestart
  Hashim\surnameend} (\bibinfo{year}{2020}): \emph{\bibinfo{title}{Sequoia: {A}
  Playground for Logicians - (System Description)}}.
\newblock In \bibinfo{editor}{Nicolas \surnamestart Peltier\surnameend} \&
  \bibinfo{editor}{Viorica \surnamestart Sofronie{-}Stokkermans\surnameend},
  editors: {\slshape \bibinfo{booktitle}{Automated Reasoning - 10th
  International Joint Conference, {IJCAR} 2020, Paris, France, July 1-4, 2020,
  Proceedings, Part {II}}}, {\slshape \bibinfo{series}{Lecture Notes in
  Computer Science}} \bibinfo{volume}{12167}, \bibinfo{publisher}{Springer},
  pp. \bibinfo{pages}{480--488}, \doi{10.1007/978-3-030-51054-1_32}.

\bibitemdeclare{book}{Szabo69}
\bibitem{Szabo69}
\bibinfo{editor}{M.~E. \surnamestart Szabo\surnameend}, editor
  (\bibinfo{year}{1969}): \emph{\bibinfo{title}{The Collected Papers of Gerhard
  Gentzen}}.
\newblock \bibinfo{publisher}{North-Holland Publishing Company},
  \bibinfo{address}{Amsterdam}.

\bibitemdeclare{inproceedings}{Villadsen25}
\bibitem{Villadsen25}
\bibinfo{author}{J{\o}rgen \surnamestart Villadsen\surnameend}
  (\bibinfo{year}{2025}): \emph{\bibinfo{title}{Minimal Sequent Calculus for
  Teaching First-Order Logic: Lessons Learned}}.
\newblock In \bibinfo{editor}{Pedro \surnamestart Quaresma\surnameend},
  \bibinfo{editor}{Walther \surnamestart Neuper\surnameend} \&
  \bibinfo{editor}{Jo{\~{a}}o \surnamestart Marcos\surnameend}, editors:
  {\slshape \bibinfo{booktitle}{Proceedings of the 13th International Workshop
  on Theorem Proving Components for Educational Software (ThEdu'24)}},
  {\slshape \bibinfo{series}{{EPTCS}}} \bibinfo{volume}{419}, pp.
  \bibinfo{pages}{75--89}, \doi{10.4204/EPTCS.419.5}.

\bibitemdeclare{inproceedings}{FMTea}
\bibitem{FMTea}
\bibinfo{author}{Jørgen \surnamestart Villadsen\surnameend} \&
  \bibinfo{author}{Frederik~Krogsdal \surnamestart Jacobsen\surnameend}
  (\bibinfo{year}{2021}): \emph{\bibinfo{title}{Using {Isabelle} in Two Courses
  on Logic and Automated Reasoning}}.
\newblock In \bibinfo{editor}{João~F. \surnamestart Ferreira\surnameend},
  \bibinfo{editor}{Alexandra \surnamestart Mendes\surnameend} \&
  \bibinfo{editor}{Claudio \surnamestart Menghi\surnameend}, editors: {\slshape
  \bibinfo{booktitle}{Formal Methods Teaching}}, \bibinfo{publisher}{Springer},
  pp. \bibinfo{pages}{117--132}, \doi{10.1007/978-3-030-91550-6\_9}.

\end{thebibliography}

\newpage

\section*{Appendix: The CoreCalc Formalization in Isabelle/HOL}

\

\noindent
Online: \url{https://proof.compute.dtu.dk/CoreCalc/} (99 lines)

\

\subsection*{Listing 1: The Sequent Calculus and the Automatic Prover (Micro-Prover)}

\

\begin{footnotesize}

\begin{verbatim}
datatype form =
  Pro nat (‹⋅›) |
  Neg form (‹∼›) |
  Imp form form (infixr ‹→› 100)

primrec semantics (infix ‹⊨› 50) where
  ‹I ⊨ ⋅n = I n› |
  ‹I ⊨ ∼ p = (¬ I ⊨ p)› |
  ‹I ⊨ p → q = (I ⊨ p ⟶ I ⊨ q)›

abbreviation sc (‹⟦_⟧›) where ‹⟦I⟧ X Y ≡ (∀p ∈ set X. I ⊨ p) ⟶ (∃q ∈ set Y. I ⊨ q)›

inductive SC (infix ‹⪢› 50) where
  Neg_L: ‹∼ p # X ⪢ Y› if ‹X ⪢ p # Y› |
  Neg_R: ‹X ⪢ ∼ p # Y› if ‹p # X ⪢ Y› |
  Imp_L: ‹p → q # X ⪢ Y› if ‹X ⪢ p # Y› and ‹q # X ⪢ Y› |
  Imp_R: ‹X ⪢ p → q # Y› if ‹p # X ⪢ q # Y› |
  Set_L: ‹X' ⪢ Y› if ‹X ⪢ Y› and ‹set X' = set X› |
  Set_R: ‹X ⪢ Y'› if ‹X ⪢ Y› and ‹set Y' = set Y› |
  Basic: ‹p # _ ⪢ p # _›

function mp where
  ‹mp A B (∼ p # C) [] = mp A B C [p]› |
  ‹mp A B C (∼ p # D) = mp A B (p # C) D› |
  ‹mp A B (p → q # C) [] = (mp A B C [p] ∧ mp A B (q # C) [])› |
  ‹mp A B C (p → q # D) = mp A B (p # C) (q # D)› |
  ‹mp A B [] [] = (set A ∩ set B ≠ {})› |
  ‹mp A B (⋅n # C) [] = mp (n # A) B C []› |
  ‹mp A B C (⋅n # D) = mp A (n # B) C D›
  by pat_completeness simp_all

termination
  by (relation ‹measure (λ(_, _, C, D). 2 * (∑p ← C @ D. size p) + size (C @ D))›) simp_all

lemma main: ‹(∀I. ⟦I⟧ (map ⋅ A @ C) (map ⋅ B @ D)) ⟷ mp A B C D›
  by (induct rule: mp.induct) (auto 5 2)

definition prover (‹⊢›) where ‹⊢ p ≡ mp [] [] [] [p]›

theorem prover_correct: ‹(∀I. I ⊨ p) ⟷ ⊢ p›
  unfolding prover_def by (simp flip: main)

export_code ⊢ in SML
\end{verbatim}

\end{footnotesize}

\newpage

\subsection*{Listing 2: Relating the Calculus and the Prover}

\

\begin{footnotesize}

\begin{verbatim}
lemma MP: ‹mp A B C D ⟹ set X ⊇ set (map ⋅ A @ C) ⟹ set Y ⊇ set (map ⋅ B @ D) ⟹ X ⪢ Y›
proof (induct A B C D arbitrary: X Y rule: mp.induct[case_names Neg_L Neg_R Imp_L Imp_R Basic])
  case (Neg_L A B p C)
  have ‹set (map ⋅ A @ C) ⊆ set X› ‹set (map ⋅ B) ⊆ set (p # Y)›
    using Neg_L(3,4) by auto
  then have ‹∼ p # X ⪢ Y›
    using Neg_L(1,2) SC.Neg_L by simp
  then show ?case
    using Neg_L(3) Set_L by fastforce
next
  case (Neg_R A B C p D)
  have ‹set (map ⋅ A @ C) ⊆ set (p # X)› ‹set (map ⋅ B @ D) ⊆ set Y›
    using Neg_R(3,4) by auto
  then have ‹X ⪢ ∼ p # Y›
    using Neg_R(1,2) SC.Neg_R by simp
  then show ?case
    using Neg_R(4) Set_R by fastforce
next
  case (Imp_L A B p q C)
  have ‹set (map ⋅ A @ C) ⊆ set X› ‹set (map ⋅ B) ⊆ set Y›
    using Imp_L(4,5) by auto
  moreover from this have ‹set (map ⋅ A @ C) ⊆ set (q # X)› ‹set (map ⋅ B) ⊆ set (p # Y)›
    by auto
  ultimately have ‹p → q # X ⪢ Y›
    using Imp_L(1-3) SC.Imp_L by simp
  then show ?case
    using Imp_L(4) Set_L by fastforce
next
  case (Imp_R A B C p q D)
  have ‹set (map ⋅ A @ C) ⊆ set (p # X)› ‹set (map ⋅ B @ D) ⊆ set (q # Y)›
    using Imp_R(3,4) by auto
  then have ‹X ⪢ p → q # Y›
    using Imp_R(1,2) SC.Imp_R by simp
  then show ?case
    using Imp_R(4) Set_R by fastforce
next
  case (Basic A B)
  obtain n where ‹n ∈ set A› ‹n ∈ set B›
    using Basic(1) by auto
  then have ‹set (⋅n # X) = set X› ‹set (⋅n # Y) = set Y›
    using Basic(2,3) by auto
  then show ?case
    using Set_L Set_R SC.Basic by metis
qed simp_all

theorem OK: ‹(∀I. ⟦I⟧ X Y) ⟷ X ⪢ Y›
  by (rule, use MP main[of ‹[]› _ ‹[]› _] in simp, induct rule: SC.induct) auto

corollary ‹(∀I. I ⊨ p) ⟷ [] ⪢ [p]›
  using OK[of ‹[]› ‹[p]›] by simp
\end{verbatim}

\end{footnotesize}

\end{document}